\documentclass[a4paper]{jpconf}
\usepackage{graphicx}
\usepackage{iopams}
\usepackage{mydefs}
\usepackage{amsmath}
\begin{document}
\title{Pair Creation: from Virtual to Real}
\author{C~Schubert$^{1}$
}
\address{$^{1}$ Facultad de Ciencias F{\'{\i}}sico-Matem{\'{a}}ticas, Universidad Michoacana de San Nicol{\'{a}}s de Hidalgo, Avenida Francisco J. M{\'{u}}jica, 58060, Morelia, Mexico. Contact~Phone:~+524432423361}

\ead{christianschubert137@gmail.com}

\begin{abstract}
In quantum field theory the concept of virtual particles is often considered as redundant, since particles measured by a detector are always real. Nevertheless, for the process of pair creation by an external field modelling it as a tunneling of virtual particles into real ones allows one to make very nontrivial predictions, as I will show with examples from quantum electrodynamics.
\end{abstract}

\section{Introduction: Sauter-Schwinger pair creation}

\begin{figure}[h]
\begin{center}
\includegraphics[scale=.7]{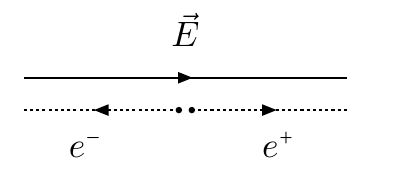}
\end{center}
\caption{\label{fig-pairtunnel}Pair creation by an external field.}
\end{figure}

In 1931, just three years after Dirac's invention of the Dirac equation, Sauter \cite{sauter} 
solved the Dirac equation in a constant electric field, and found a ``probability for
a transition from positive to negative momentum'', later
interpreted as electron-positron pair creation by the field. Mathematically, this process is akin to the
quantum mechanical tunneling through an energetically forbidden region, and 
nowadays often interpreted as a conversion of virtual into real particles:
due to a statistical fluctuation governed by the time-energy uncertainty relation, 
a virtual pair separates out far enough to draw its rest mass energy from the field
and become real (Fig. \ref{fig-pairtunnel}).

Twenty years later, Schwinger \cite{schwinger51} obtained his famous formulas for the imaginary parts
of the one-loop effective actions in a constant field for spinor and scalar QED:

\begin{eqnarray}
{\rm Im} {\cal L}^{(1)}(E) &=&  \frac{m^4}{8\pi^3}
\beta^2\, \sum_{k=1}^\infty \frac{1}{k^2}
\,\exp\left[-\frac{\pi k}{\beta}\right]
\, ,
\nonumber\\
{\rm Im}{\cal L}_{\rm scal}^{(1)}(E) 
&=&
-\frac{m^4}{16\pi^3}
\beta^2\, \sum_{k=1}^\infty \frac{(-1)^{k}}{k^2}
\,\exp\left[-\frac{\pi k}{\beta}\right]
\nonumber\\
\label{schwinger}
\end{eqnarray}
($\beta = eE/m^2$). 
Assuming that the pair production rate $P$ is small, it can be approximately computed from the 
imaginary part of the effective action by $P \approx 2 {\rm Im}\Gamma (E)$. We note that

\begin{itemize}

\item
${\rm Im}{\cal L}(E)$ depends on $E$ non-perturbatively, which is a confirmation
of the  tunneling picture. 

\item
The $k\geq 2$ terms carry information on the coherent creation of $k$ pairs in
one Compton volume. 

\item
The pair creation probability is exponentially small for 
$E \ll E_{\rm crit} = \frac{m^2}{e} \approx 10^{18} {\rm V}/{\rm m}$.

\end{itemize}

The calculation of pair creation rates for generic electric fields requires
approximative methods:

\begin{itemize}

\item
Until recent years, most such results were obtained using
WKB \cite{keldysh,breitz1970,narnik1970,popov1972}. 
A more sophisticated version of WKB is the {\it worldline instanton} formalism
\cite{afalma,63,64}.

\item
The quantum kinetic approach, based on a {Vlasov-type equation} \cite{kescm,sbrspt,healgi}. 

\item
The {Dirac-Heisenberg-Wigner formalism},
a phase-space approach to QED based on a gauge-invariant density operator \cite{ilmaza}.

\end{itemize}

\section{Worldline instantons}

The worldline instanton formalism is based on Feynman's worldline representation of the scalar QED effective action \cite{feynman1950},
\bear
\Gamma_{\rm scal} [A] &=&
\int_0^{\infty}{dT\over T}\, \e^{-{m^2}T}
\int {\cal D}x(\tau) 
\, \e^{-S[x(\tau)]}
\, ,
\nonumber\\
S[x(\tau)] &=& 
\int_0^Td\tau 
\Bigl({\dot x^2\over 4} +ieA\cdot \dot x \Bigr)
\, .
\nonumber\\
\ear
Here $m$ and $T$ are the mass and proper time of the loop scalar,
and the path integral runs over closed trajectories with periodicity $T$ in (euclidean)  spacetime. 
In 1982, Affleck et al. \cite{afalma} showed that, for the imaginary part of the effective action, it can
be a good approximation to replace the path integral by a single stationary trajectory (the worldline instanton).
For the constant field case, this actually reproduces Schwinger's exact result \eqref{schwinger}. In the general case,
it is a semiclassical approximation expected to work well for sufficiently large mass. 

For a constant electric field pointing into the $z$ direction, ${\vec E} = (0,0,E)$, the instanton is a circle with radius $m/eE$ in the
euclidean $zt$ - plane,

\bear
x^{\rm cl}(u) &=& {m\over eE}\,\Bigl(x_1,x_2,{\rm cos}(2k\pi u),{\rm sin}(2k\pi u)\Bigr)
\ear
with winding number $k$ and worldline action 

\bear
S[x^{\rm cl}] &=& k\pi\, {m^2\over eE}
\, .
\ear
Thus the $k$th instanton reproduces the corresponding term in the Schwinger series \eqref{schwinger}, and \cite{afalma} also showed how to obtain the correct normalization
from the determinant of the fluctuation operator around the instanton solution $x^{\rm cl}(u)$. 

\begin{figure}[ht]
\begin{center}
\includegraphics[scale=.4]{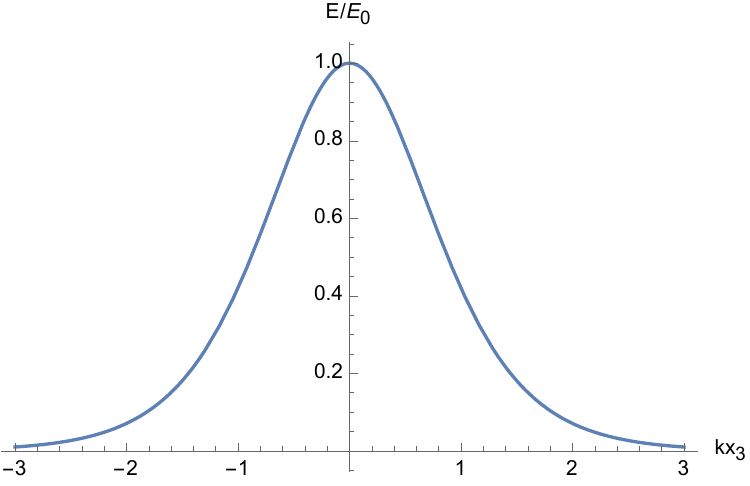}
\label{fig-bump}
\end{center}
\caption{Space-like Sauter field.}
\end{figure}

Only in 2005  \cite{63} was this elegant approach to electric pair creation generalized to non-constant fields, as well as to the inclusion of spin, and shortly after \cite{64} 
a generalization of the
Gelfand-Yaglom theorem was used to express the fluctuation determinant purely in terms of the zero modes $\eta_{\mu}^{(\lambda)}$ of the fluctuation operator:

\bear
{\displaystyle \int_{x(T)=x(0)}}\hspace{-4pt}{\cal D}x(\tau)
\, e^{-S[x(\tau)]}
\approx
{
\e^{-S[x^{\rm cl}](T)}\over (4\pi T)^2}
\sqrt{
\biggl\vert {\rm det}\Bigl[\eta^{(\lambda)}_{\mu,{\rm free}}(T)\Bigr]\biggr\vert\over
\biggl\vert {\rm det}\Bigl[\eta^{(\lambda)}_{\mu}(T)\Bigr]\biggr\vert}
\, .
\ear
A nice case where the worldline instanton can be calculated explicitly is the {\it space-like Sauter field}, which depends only on one space-like direction, say $x_3$, 
and also points into that direction:

\bear
E(x_3)= \frac{E_0}{{\rm cosh}^2(kx_3)} \, .
\ear
Thus it presents a ``spacelike bump'' whose width depends on the parameter $k$ (Fig. \ref{fig-bump}).

\begin{figure}[ht]
\begin{center}
\includegraphics[scale=.6]{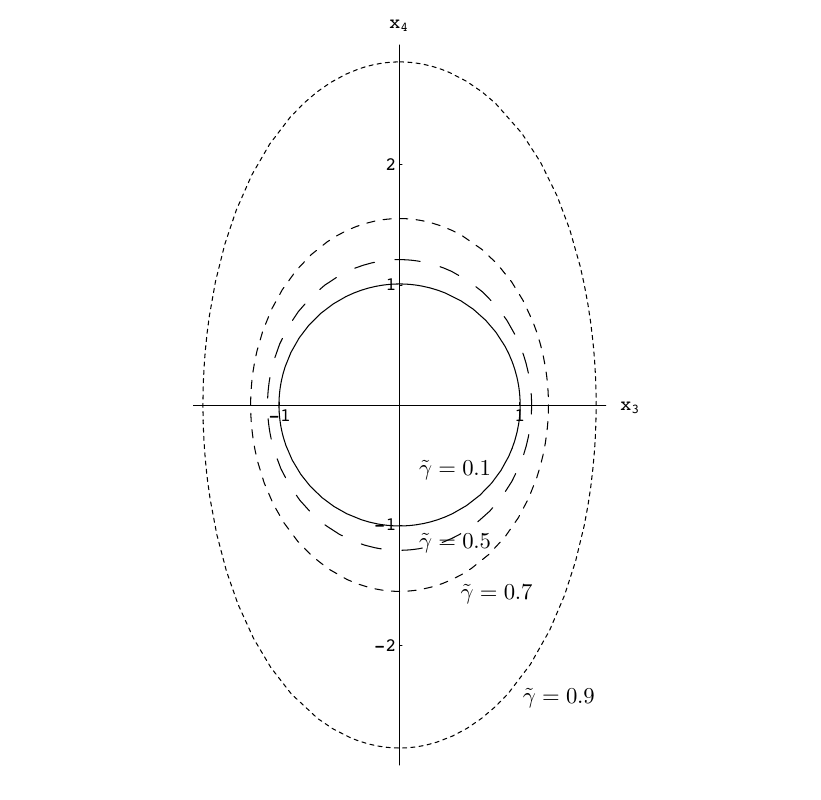}
\end{center}
\caption{Worldline instantons for the space-like Sauter field.}
\label{fig-wlinstbump}
\end{figure}

Introducing the ``inhomogeneity parameter'' $\tilde \gamma\equiv \frac{mk }{eE}$,  
the instanton solution can be written as \cite{63}
\bear
x_3(u)&=&
{m\over eE}{1\over\tilde\gamma}\,{\rm arcsinh}\biggl({\tilde\gamma\over
\sqrt{1-\tilde\gamma^2}}\,\sin(2k\pi u)\biggr)\, ,\nonumber\\
x_4(u)&=&
{m\over eE}{1\over\tilde\gamma \sqrt{1-\tilde\gamma^2}}\,{\rm arcsin}
\bigl(\tilde\gamma \cos(2n\pi u)\bigr)
\, .
\nonumber\\
\ear
A plot of these solutions is shown in Fig. \ref{fig-wlinstbump}.

Note that for $\tilde\gamma\to 0$ we return to the constant-field case, while with increasing $\tilde\gamma$ the instanton trajectories become
more and more oblong, until at $\tilde\gamma =1$ they cease to exist. The instanton action is 
\bear
S[x^{\rm cl}]&=&n\, \frac{m^2 \pi}{e E}\left(\frac{2}{1+\sqrt{1-\tilde\gamma^2}}\right) \, .
\ear
It increases with increasing $\tilde\gamma$, implying a decrease of the pair creation rate.

\begin{figure}[h]
\centerline{\includegraphics[scale=.6]{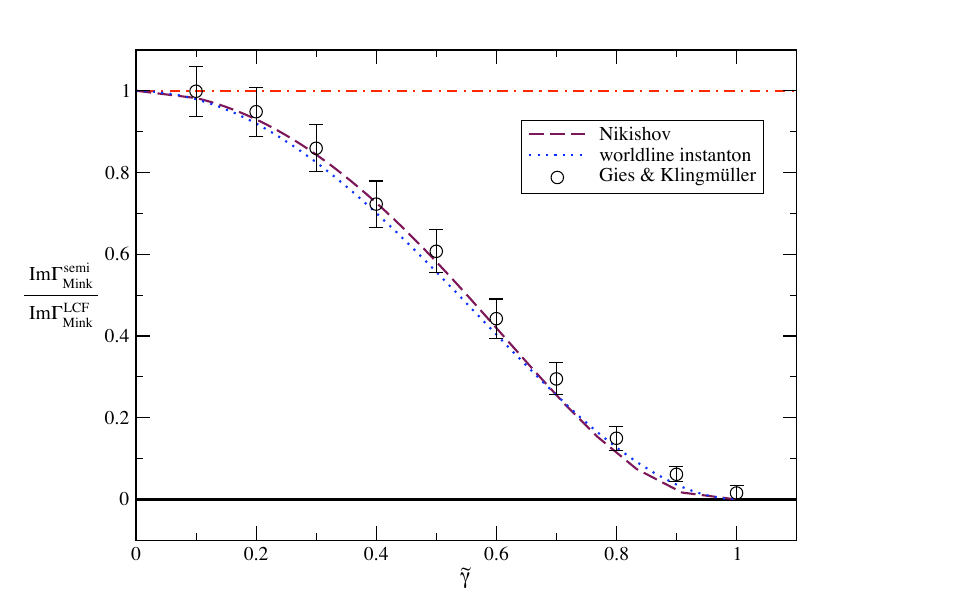}}
\caption{Comparison of the instanton approximation of the imaginary part of the effective action for the spacelike Sauter field with two other methods.}
\label{fig-wlinstcompare}
\end{figure}

In Fig. \ref{fig-wlinstcompare} we show a plot of the pair creation rate, normalized by the ``locally constant field approximation'',
and comparing the worldline instanton approximation with two different calculations, namely a direct Monte Carlo calculation of the
worldline path integral \cite{giekli} and a numerical evaluation of a different integral representation by Nikishov \cite{nikishov}.
We see that the agreement is excellent, even far from the large-mass limit. 

More importantly for our present topic, all three methods indicate that there is no pair creation at all for $\tilde\gamma > 1$!
This fits into the vacuum tunneling picture: the limiting case $\tilde\gamma = 1$ 
corresponds to one particle running from $x_3= 0$  to $\infty$ and the other one from $x_3= 0$ to
$-\infty$. Thus for $\tilde\gamma > 1$ the field has insufficient extent to provide each virtual particle with its rest mass energy. 
Although the field may contain sufficient energy for producing many pairs, the pair creation process cannot proceed (note the analogy with the
photo-electric effect).

\section{Influence of the mutual attraction in Sauter-Schwinger pair creation}

The one-loop effective action knows only about the interaction of each particle with the external field. 
A more thorough treatment should also take the interaction between the two members of each pair into account. 
A priori one could think about its effect in two ways:

\benn

\item
Since the force is attractive, it should make it more difficult for the particles
to separate out, thus the pair-creation probability should go down.

\item
Since the pair eventually will materialize with a negative Coulomb interaction
energy, which subtracts from their rest mass energies,  the field 
has to contribute less energy, therefore
the pair-creation probability should go up.

\enn

This question was resolved already in 1984 in an important but little-known paper by Lebedev and Ritus \cite{lebrit} (see also \cite{18,37}). 
They calculated the first radiative correction to the one-loop effective Lagrangian in a constant field (the ``two-loop Euler-Heisenberg Lagrangian''),
which in QED perturbation theory is represented by the diagram shown in Fig. 5 (the double line denotes the exact electron propagator
in the field).

\begin{figure}[h]
\begin{center}
\includegraphics[scale=.1]{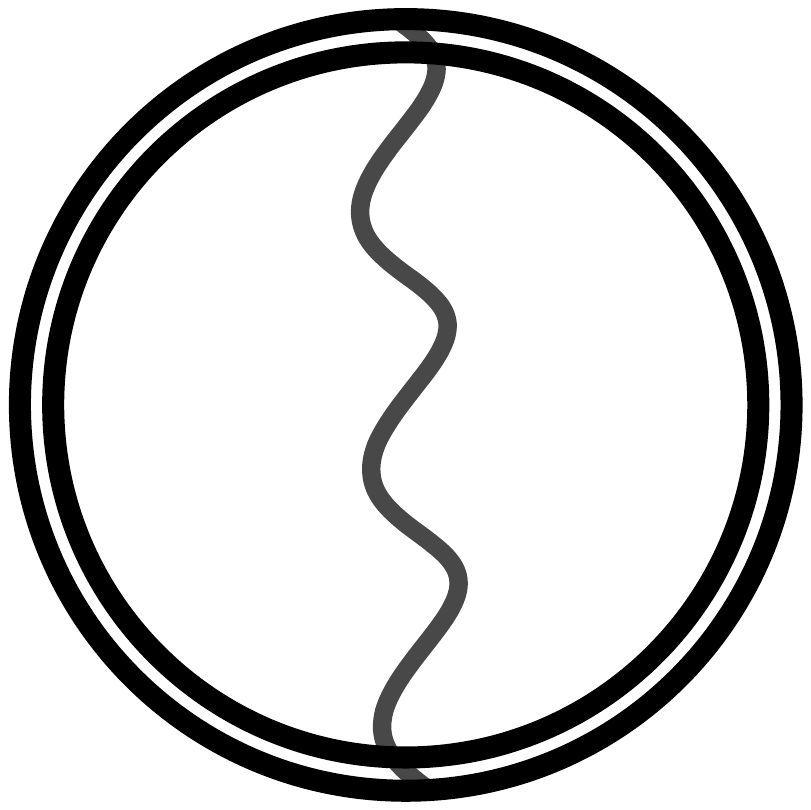}
\label{fig-EHL1PI}
\end{center}
\caption{First radiative correction to the Euler-Heisenberg Lagrangian.}
\end{figure}

The imaginary part of this Lagrangian holds just the information on the effect of a single photon interchange between the two particles
that are in the process of turning from virtual to real, and the authors were able to show that, at least in the weak-field limit, this effect leads
to an increase in the pair-production rate, thus supporting the second point of view. Moreover, they showed that
the increase corresponds exactly to the tunneling calculation if one assumes that the
interaction energy kicks in at the moment when the pair has separated our the 
minimal distance required for extracting their rest mass energies from the field.

\section{$E(t)$: the Quantum Vlasov Equation}

\begin{figure}[ht]
\begin{center}
\includegraphics[scale=.7]{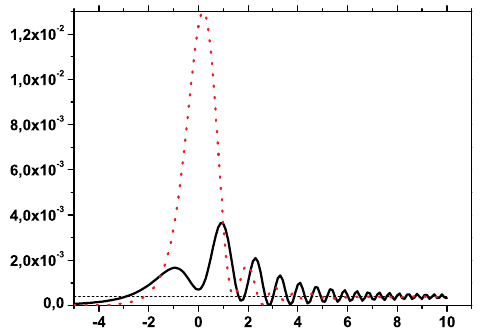}
 \caption{${\cal N}(t)$ for a constant field (solid line = fermion, dotted line = scalar).}
 \label{fig-fedotov_etal}  
\end{center} 
\end{figure}

For a purely time-dependent field $E(t)$  the spatial momentum $\bf k$ is a good quantum number, so that
one can derive an evolution equation at fixed $\bf k$ for the density of pairs ${\cal N}(t)$
(scalar case):

\begin{eqnarray}
\dot{\cal N} (t)
&=& \frac{\dot\omega (t)}{2\omega (t)} \int_{-\infty}^{t} dt'  \frac{\dot\omega (t')}{\omega (t')}
(1+2 {\cal N} (t') )  \cos \Bigl[ 2 \int_{t'}^{t} dt'' \omega (t'')  \Bigr]
\end{eqnarray}
where
\begin{eqnarray}
\omega^2 (t) &=& (k_{\parallel} - qA_{\parallel} (t))^2 + {\bf k}_{\perp}^2 + m^2
\, .
\end{eqnarray}
This equation is hard to solve analytically, unless one makes further approximations, but very suitable for
numerical evaluation.
${\cal N}(t)$ is zero at $t = -\infty$, and for $t\to\infty$ turns into the density of created pairs
with fixed momentum $\bf k$ ($\parallel$ and $\perp$ refer to the direction of the field). 
In Fig. \ref{fig-fedotov_etal} we show the time evolution of ${\cal N}(t)$ for a constant field 
\cite{fgks}. 

In \cite{84,101,147} an infinite family of analytic solutions to the Vlasov equation was found, related
to the well-known solitonic solutions of the Korteweg-de-Vries equation. 
The simplest one has the gauge potential 
\begin{eqnarray}
qA(t) = k_{\parallel} - \sqrt{k_{\parallel}^2+ \frac{2\omega_0^2}{\cosh^2(\omega_0 t)}} \, ,
\end{eqnarray}
where $\omega_0 = \sqrt{{\bf k}^2 +m^2}$, and it leads to a simple exact formula for ${\cal N}(t)$,
\bear
{\cal N}(t) = \frac{1}{8 \cosh^4 (\omega_0 t)}
\, .
\ear
Thus ${\cal N}(t)$ for $t\to\infty$ returns to zero, and no pairs really emerge at that particular momentum $\bf k$
(although the total pair-creation rate is not zero). 
The external field excites the vacuum, but no particles materialize.

This raises an obvious question - what would one find in a measurement at finite $t$?
This is far from clear, since ${\cal N}(t)$ is actually ambiguous at finite $t$, namely dependent on the
choice of a local adiabatic basis. For some opinions see \cite{dabdun2014,dabdun2016,ildertonadiabatic}.

\section{Dirac-Heisenberg-Wigner formalism}

The Dirac-Heisenberg-Wigner formalism has been applied to Sauter-Schwinger pair creation only relatively recently \cite{hebenstreit,kohlfuerst, dialko}.
As a phase-space approach, it allows one to follow the evolution of the charge and number densities in both $x$-space and momentum space.
In \cite{dialko} this was carried out for the case of a time-like Sauter pulse in 1+1 dimensions,
\bear
E(x,t) = E_0 \, \sech^2(t/\tau)  exp\Bigl(-\frac{x^2}{2\lambda^2}\Bigr)
\, .
\ear
They find that this evolution involves three different time scales:

\benn

\item
Early build-up of a narrow peak at $p=0$.

\item
Around time $T_1$, a side peak appears. 

\item
Around time $T_2$, the side peak wave packet starts to follow the classical trajectory (and is now called ``pre-particle'' by the authors).

\item
Around time $T_3$ the central peak has faded away.

\enn

\begin{figure}[h]
{\centering
\includegraphics[scale=.75]{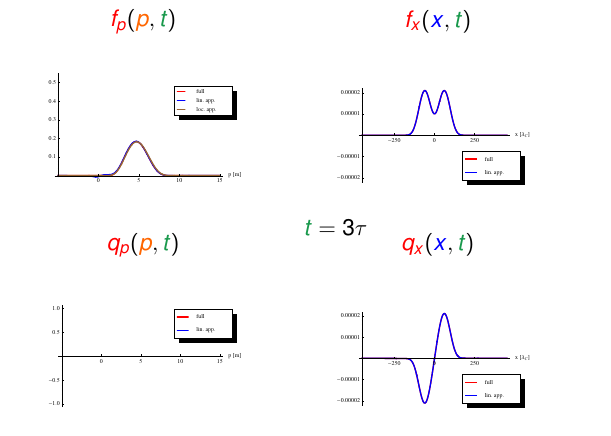}
$\quad\qquad$
\vspace{150pt}
\includegraphics[scale=.55]{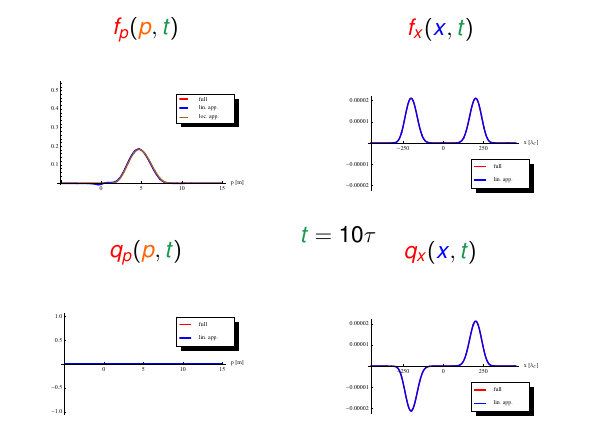}
}
\vspace{-140pt}
\caption{Phase-space distributions of particle number and charge in a timelike Sauter pulse.}
\label{fig-kohlfuerst}
\end{figure}

In Fig. \ref{fig-kohlfuerst}
\footnote{I thank C. Kohlfürst for providing this figure.}
 these distributions are shown for two different times, $t=3\tau$ and $t=10\tau$. 

However, further investigation seems to be called for to establish the universality of this complex birth-process. 

\section{Entanglement in Sauter-Schwinger pair creation}

90 years after Schr\"odinger's invention of the concept of entanglement, it has finally turned into
a central topic of contemporary physics, and even become relevant for collider physics \cite{afik}.
However, the quantum information aspects of Sauter-Schwinger pair creation remain
largely unexplored. 
In the very recent \cite{charaj}, S.M. Chandran and K. Rajeev 
used the Dirac-Heisenberg-Wigner formalism for calculating the pairwise mutual
entanglement entropy for pair creation in a timelike Sauter pulse. 
To cite here just their main result, for the entanglement scaling they find a transition from an area law to a (near) volume law 
due to the pair creation process.

\section{Summary}

To summarize, pair creation in external fields is a much more complex process than was previously realized,
and may tell us new things about quantum field theory itself.
The Dirac-Heisenberg-Wigner formalism has recently emerged as the most suitable one for its detailed study in space-time,
both from the physics and the information-theoretical point of view.

\end{document}